\documentclass[runningheads]{llncs}
\usepackage{booktabs}
\usepackage{array}
\usepackage{xcolor}
\usepackage{pgfplots}
\usepgfplotslibrary{groupplots}
\pgfplotsset{compat=1.16}
\usepackage{url}
\usepackage[hidelinks,pdftitle={How Fast Do DNS Filters Block Fresh Phishing? A Pre-registered Three-Vantage Re-measurement of Quad9, Cloudflare 1.1.1.2 and Public Blocklists},pdfauthor={Abhijeet Apsunde},pdfkeywords={DNS filtering, phishing, protective DNS, Quad9, Cloudflare, blocklists, measurement, pre-registration}]{hyperref}
\newcommand{\serOpQ}{(0,10.9) (1,11.8) (2,12.1) (3,11.7) (4,13.2) (5,28.1) (6,28.1) (7,28.9) (8,34.0) (9,61.7) (10,21.8) (11,22.2) (12,18.2)}
\newcommand{\serOpC}{(0,64.0) (1,65.4) (2,67.3) (3,70.4) (4,70.2) (5,70.7) (6,70.6) (7,71.6) (8,71.7) (9,72.2) (10,73.4) (11,71.8) (12,69.2)}
\newcommand{\serOpT}{(0,31.6) (1,32.3) (2,32.5) (3,32.6) (4,33.9) (5,35.0) (6,48.5) (7,58.7) (8,75.4) (9,81.4) (10,80.8) (11,77.1) (12,76.9)}
\newcommand{\serOpS}{(0,0.0) (1,0.0) (2,0.0) (3,0.0) (4,0.0) (5,0.0) (6,0.0) (7,0.0) (8,0.0) (9,0.0) (10,0.0) (11,0.0) (12,0.0)}
\newcommand{\serCpQ}{(0,4.2) (1,4.4) (2,5.6) (3,7.9) (4,55.9) (5,99.6) (6,99.9) (7,99.8) (8,99.8) (9,99.7) (10,99.9) (11,99.9) (12,100.0)}
\newcommand{\serCpC}{(0,1.5) (1,1.5) (2,1.5) (3,2.0) (4,2.4) (5,4.9) (6,7.1) (7,8.0) (8,14.6) (9,98.4) (10,99.9) (11,99.9) (12,100.0)}
\newcommand{\serCpT}{(0,4.9) (1,5.1) (2,5.2) (3,5.5) (4,20.6) (5,31.5) (6,45.6) (7,66.1) (8,99.9) (9,95.5) (10,99.9) (11,99.9) (12,100.0)}
\newcommand{\serCpS}{(0,0.0) (1,0.0) (2,0.0) (3,0.0) (4,0.0) (5,0.0) (6,0.0) (7,0.0) (8,0.0) (9,2.3) (10,13.5) (11,27.9) (12,99.2)}

\newif\ifdraft
\draftfalse

\begin{document}
\title{How Fast Do DNS Filters Block Fresh Phishing? A Pre-registered Three-Vantage Re-measurement of Quad9, Cloudflare 1.1.1.2 and Public Blocklists}
\titlerunning{DNS filters and fresh phishing, v2}
\author{Abhijeet Apsunde\orcidID{0009-0004-6618-7450}}
\institute{Independent researcher}
\maketitle
\begin{abstract}
A home or small-office resolver can forward to one upstream and also load local blocklists.
Quad9 and Cloudflare 1.1.1.2 filter malicious domains in general (malware, botnet and phishing); this paper measures one slice of that job.
Which combination blocks the most fresh phishing, how fast, and at what false-positive cost?
This paper replaces a one-week pilot whose analysis undercounted wildcard blocklists, refreshed
lists once a day and counted every resolving domain as live. From 27 November to 4 December 2026
we sampled every newly listed domain from two feeds (OpenPhish and the CERT Polska warning list;
9{,}646 domains common to three vantages) and queried Quad9, Cloudflare 1.1.1.2 and an unfiltered
control from cloud machines in Atlanta, Frankfurt and Singapore at 13 checkpoints over 168 hours.
An isolated machine fetched each page so that only live phishing is counted, and hourly list versions
were matched with wildcard-aware rules. The hypotheses, tests and decision rules were registered
before collection.
On the pre-registered pooled tests Quad9 is far ahead at 6 hours (88\% against 19\%), the two are level at 24 hours (93\%
and 94\%), and Cloudflare is ahead at 168 hours (95\% against 86\%); at one hour the leader depends on the vantage.
But 82\% of the live own-domain sample came from the CERT Polska list, and all four consumers of public
intelligence we tested appear to ingest it: Quad9 within hours, Hagezi TIF within 12 hours, Cloudflare within a day, Steven Black within a week.
On the OpenPhish feed, which we treat as the independent sample, Cloudflare 1.1.1.2 leads
(70\% against 12\% at one hour, 69\% against 18\% at 168 hours, with the lead significant at all four tested checkpoints), Quad9's blocks of the same domains lapse within days, and Hagezi TIF alone reaches 81\% at 24 hours.
On shared-hosting phishing Cloudflare blocks 97\% and Quad9 8\%, mostly because of one platform.
Popular-domain false positives are 0.2 to 0.9\% for the malware filters and 4.6\% for the ad-oriented Hagezi PRO++.
\end{abstract}

%--------------------------------------------------------------------
\section{Introduction}
A household that wants DNS-level protection against phishing must pick an upstream resolver and, optionally,
local blocklists. The services we test are general malicious-domain filters, so the question is narrower than their purpose: we measure fresh phishing only, and nothing here says how they compare on malware or botnet domains.
The practical question is:
\emph{for a resolver that can forward to exactly one upstream and also load local blocklists, which combination blocks the
most fresh phishing, how quickly, and at what false-positive cost?}

A pilot study \cite{pilot} answered it with one week of data from three vantages. Review of its code and data, prompted by
a blocklist maintainer's feedback, found three method errors: (i) the Hagezi lists are wildcard-format, so a listed domain
also blocks its subdomains, but the pilot counted only exact entries; (ii) lists were downloaded once a day although they
are rebuilt several times a day, so the rise at 24 hours was probably a refresh artifact; (iii) any domain that resolved
on the control counted as live, so parked, taken-down and interstitial pages stayed in the denominator. This paper
re-collects with those fixed and a registered analysis plan \cite{prereg}. The pilot is not pooled with it.

Contributions: (1) a re-measurement with 13 checkpoints, five-minute scheduling and hourly list versions;
(2) a page-fetching labeller that restricts the denominator to live phishing; (3) wildcard-aware list matching scored against the list
version in force at each checkpoint; (4) registered tests, with the departures and a post hoc stratification by feed labeled as such;
and (5) the finding that the choice of feed can decide the result, because one of the two feeds is ingested by the services under test.

%--------------------------------------------------------------------
\section{Related Work}\label{sec:related}
Independent measurements of protective DNS are few. Quad9 reports that one of its threat-intelligence providers ingests the
list a third-party test used, which raised the test result \cite{quad9tests}. A 2019 blog test of eleven public resolvers on
20 live domains found none blocked all \cite{skadlig2020}. A September 2026 benchmark of four services on 100 sites found phishing the weak category,
with Cloudflare at 74\% and Quad9 at 36\% \cite{ispreview2026}. We sample the same domains repeatedly over a week from fixed
vantages, so block rates are measured against time since first sighting. Tranco \cite{tranco} supplies the benign sample.

%--------------------------------------------------------------------
\section{Method}
\subsection{Vantages, feeds and sampling}
Cloud virtual machines (Vultr) in Atlanta, Frankfurt and Singapore, outside any home network, ran identical collectors from cron every five minutes
from 27 November 2026 20:02 UTC. Phishing sources are the OpenPhish community feed (polled every 30 minutes; an assumption,
to be polite) and the CERT Polska warning list (every five minutes). The first pass over the CERT Polska list only seeds the seen set;
OpenPhish entries are treated as fresh. Every newly listed domain is sampled; if a poll yields more than 1{,}500 new domains,
the first 1{,}500 in SHA-256 order are kept so all machines pick the same domains (the largest poll yielded 291, so the cap never bound).
Sampling stopped on 4 December at 20:02 UTC and every domain was followed for 168 hours (data frozen 11 December).
Singapore's last CERT Polska poll ran just after the cutoff and missed 18 domains the other two sampled, so all analyses use
the 9{,}646 domains common to all vantages.

\subsection{Checkpoints and arms}
Each domain is queried at 0, 15, 30 minutes and 1, 2, 3, 4, 6, 12, 24, 48, 72 and 168 hours after first sighting. A result is valid only if
made within 10 minutes of its due time (up to 6 hours) or 30 minutes (later); no query in the study was late. Resolvers, over plain DNS with \texttt{dig}:
Quad9 \texttt{9.9.9.9}, Cloudflare \texttt{1.1.1.2} (malware filter), Cloudflare \texttt{1.1.1.1} as the unfiltered control, and Google \texttt{8.8.8.8} as a second control.
A block is NXDOMAIN (Quad9) or \texttt{0.0.0.0} or an empty answer (Cloudflare) while the control answers; the Extended DNS Error is stored and
the EDE-confirmed counts equal the signature counts in every table cell we checked except one (Singapore, Quad9, one hour: 23.6\% against 23.7\%).
Local lists are matched offline: Hagezi PRO++ and TIF \cite{hagezi} (wildcard format, parent matches count), Steven Black's unified hosts \cite{stevenblack}
(exact match only), and Hagezi Badware Hoster and Dynamic DNS as secondary arms. Lists are polled hourly with a conditional GET, every distinct version is kept, and each
checkpoint records the version it used (84 PRO++, 83 TIF and 5 Steven Black versions were captured). AdGuard DNS was dropped: it is an ad and tracker
list and matched none of the pilot's 2{,}200 domains.

\subsection{Liveness labeller and definitions}
A separate isolated VM fetches each domain at the same 13 checkpoints: HTTP(S) GET of \texttt{/}, first 64 KB, at most three redirects, ports 80 and 443 only,
no JavaScript, cookies or form submission, no bodies stored, and every resolved address must be public (the socket is pinned to the checked address).
Rules assign one of: live with a credential form, live other, \emph{warned} (an interstitial such as Cloudflare's ``Suspected Phishing''),
\emph{challenge} (a bot check), parked, taken down, down, redirected to another registered domain, or blocked by our own guard.
\emph{Live} means form, other, warned or challenge; warned and challenge are always reported as their own classes, and redirected pages are a sensitivity analysis.
A (domain, checkpoint) pair is analysed when the control answered on time and the page is live, so denominators differ by checkpoint.
\emph{Own-domain} versus \emph{shared hosting} comes from the Public Suffix List private section plus a short supplement (\texttt{weebly.com}, \texttt{glitch.me}, \texttt{godaddysites.com},
\texttt{wordpress.com}, \texttt{sites.google.com}, \texttt{ipfs.io}, \texttt{github.dev}).

\subsection{Statistics}
Paired comparisons use the exact McNemar test with Newcombe 95\% intervals for the paired difference; proportions use Wilson intervals; no p-value is given below ten discordant pairs.
The primary family is H1 at 1 and 6 hours, H2 at 24 hours and H3 at 168 hours, per vantage (12 tests, Holm-corrected, family-wise 0.05). Everything else is exploratory.
The false-positive sample is 3{,}000 domains from the Tranco top 100{,}000, queried daily for 16 days.
Registration: \cite{prereg}, posted before the first domain was sampled.

%--------------------------------------------------------------------
\section{Results}\label{sec:results}
\subsection{Sample and liveness}
The common set is 9{,}646 domains: 4{,}004 from OpenPhish (714 own-domain, 3{,}290 shared hosting) and 5{,}642 from CERT Polska (5{,}195 own-domain, 447 shared).
Of all sampled domains at one hour, 28\% serve a warning interstitial, 21\% are taken down, 20\% are live pages, 15\% are down, 5\% carry a credential form,
5\% are redirected, 2\% parked and 2\% a bot check; by 168 hours 43\% are down. The primary population (own-domain, live, control answering)
is 2{,}433 domains at one hour, 1{,}895 at 24 hours and 1{,}429 at 168 hours in Atlanta; the stopping rule (500 at 24 hours) was met everywhere.
\paragraph{Labeller validation.} The registration called for a blind hand-labelled sample of 100 pages. No page bodies were stored (by design) and most pages are gone, so an AI assistant (Claude) labelled 100 stored records blind to the rule class from the stored evidence: status, final host, redirects, title, size and features (12 random records for each of eight classes, plus four more live-other records). This is weaker than viewing the pages and it is not a human or independent labeller, so we report it as a deviation (Section~\ref{sec:dev}). The assistant agreed with the rules on 85 of 100 records (two it marked unsure); 93\% of the 98 decided records agree on live against not live, the distinction the analysis uses. Agreement by rule class: warned 12/12, down 12/12, parked 12/12, redirected 12/12, live-form 11/12, challenge 10/12, live-other 9/16, taken-down 7/12. The disagreements found three rule gaps: Cloudflare's ``Suspected Malware'' interstitial was not in the warned rule (labelled taken down, 2{,}302 records); HTTP 451 ``Deployment Unavailable'' pages were counted live (400 records); and tiny pages served with status 200 whose title reads as an error were counted live (3{,}482 records). Smaller errors: a login page without a password input called live-other, a contact form with an email field called live-form, and a captcha string on an ordinary page called a challenge. Re-scoring the 6{,}184 affected labels (4.9\% of all) leaves the conclusions unchanged: the 6-, 24- and 168-hour tests keep their direction and significance, and every OpenPhish cell moves by at most 0.2 points; only the one-hour test moves, because the CERT Polska denominator falls (Atlanta Cloudflare lead 9.8 points instead of 5.4, Singapore Quad9 lead 2.2 points, $p=0.08$, instead of 9.7). The registered labels remain primary.

\subsection{Pre-registered tests}
Table~\ref{tab:prereg} gives the primary family, pooling both feeds. Quad9 leads by about 70 points at 6 hours on every vantage; the two are level at 24 hours;
Cloudflare leads by about 9 points at 168 hours on every vantage. At one hour the sign depends on the vantage: Cloudflare is ahead from Atlanta, Quad9 from Frankfurt and Singapore.
Quad9's one-hour share differs across vantages (Atlanta 8.6\%, Singapore 23.6\%, Frankfurt 30.2\%; Cochran's $Q=621$, all pairs Holm $p<10^{-4}$), while Cloudflare's
verdicts were identical on all three vantages (zero discordant domains).

\begin{table}[t]
\centering\small\setlength{\tabcolsep}{5pt}
\begin{tabular}{@{}llrrrl@{}}
\toprule
Test & Vantage & $n$ & Quad9 $-$ CF (points) & 95\% interval & Holm $p$ \\
\midrule
H1, 1 h   & Atlanta   & 2433 & $-5.4$ & $-7.1$ to $-3.7$ & $<10^{-4}$ \\
          & Frankfurt & 2436 & $+16.2$ & $+13.8$ to $+18.6$ & $<10^{-4}$ \\
          & Singapore & 2431 & $+9.7$ & $+7.4$ to $+11.9$ & $<10^{-4}$ \\
H1, 6 h   & Atlanta   & 2289 & $+69.0$ & $+66.4$ to $+71.4$ & $<10^{-4}$ \\
          & Frankfurt & 2293 & $+69.9$ & $+67.3$ to $+72.3$ & $<10^{-4}$ \\
          & Singapore & 2289 & $+69.6$ & $+67.1$ to $+72.0$ & $<10^{-4}$ \\
H2, 24 h  & Atlanta   & 1895 & $-0.8$ & $-2.2$ to $+0.6$ & 0.51 \\
          & Frankfurt & 1894 & $-1.0$ & $-2.4$ to $+0.3$ & 0.50 \\
          & Singapore & 1895 & $-0.8$ & $-2.2$ to $+0.5$ & 0.51 \\
H3, 168 h & Atlanta   & 1429 & $-8.8$ & $-10.5$ to $-7.3$ & $<10^{-4}$ \\
          & Frankfurt & 1431 & $-8.9$ & $-10.6$ to $-7.4$ & $<10^{-4}$ \\
          & Singapore & 1433 & $-8.9$ & $-10.6$ to $-7.4$ & $<10^{-4}$ \\
\bottomrule
\end{tabular}
\caption{Pre-registered primary tests, own-domain live phishing, both feeds pooled. Positive means Quad9 blocks a larger share. Exact McNemar, Holm over 12 tests.}\label{tab:prereg}
\end{table}

\subsection{The two feeds measure different things (post hoc)}\label{sec:feeds}
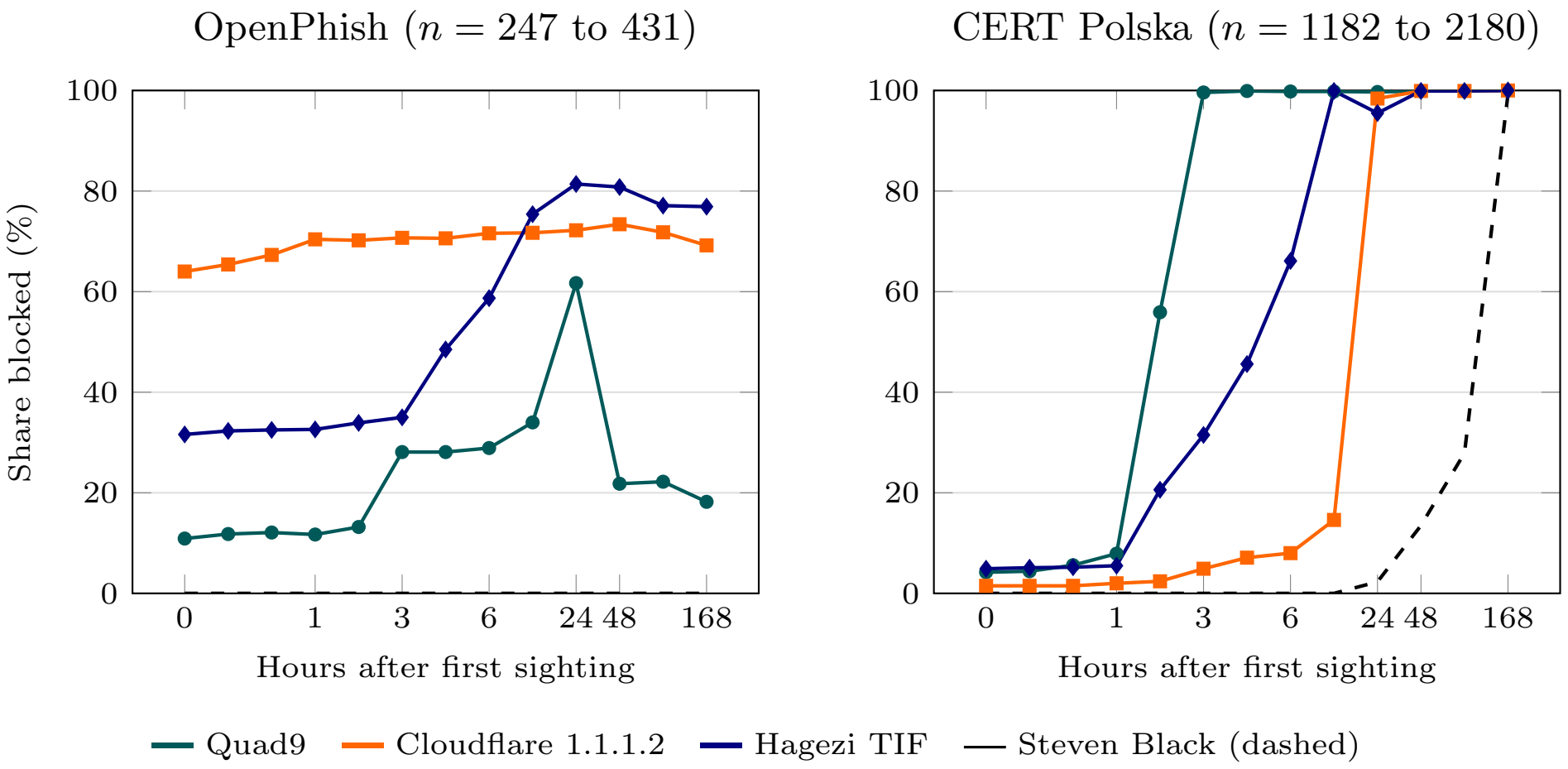
\begin{figure}[t]
\centering
\begin{tikzpicture}
\begin{groupplot}[group style={group size=2 by 1, horizontal sep=1.4cm}, width=0.54\linewidth, height=5.6cm,
  ymin=0, ymax=100, ymajorgrids, grid style={gray!25}, tick label style={font=\scriptsize}, label style={font=\scriptsize},
  title style={font=\footnotesize}, xtick={0,3,5,7,9,10,12}, xticklabels={0,1,3,6,24,48,168}, xlabel={Hours after first sighting}]
\nextgroupplot[title={OpenPhish ($n=247$ to 431)}, ylabel={Share blocked (\%)}]
\addplot[mark=*, mark size=1.2pt, thick, teal!70!black] coordinates {\serOpQ};
\addplot[mark=square*, mark size=1.2pt, thick, orange!80!red] coordinates {\serOpC};
\addplot[mark=diamond*, mark size=1.4pt, thick, blue!50!black] coordinates {\serOpT};
\addplot[mark=none, thick, dashed, black] coordinates {\serOpS};
\nextgroupplot[title={CERT Polska ($n=1182$ to 2180)}]
\addplot[mark=*, mark size=1.2pt, thick, teal!70!black] coordinates {\serCpQ};
\addplot[mark=square*, mark size=1.2pt, thick, orange!80!red] coordinates {\serCpC};
\addplot[mark=diamond*, mark size=1.4pt, thick, blue!50!black] coordinates {\serCpT};
\addplot[mark=none, thick, dashed, black] coordinates {\serCpS};
\end{groupplot}
\end{tikzpicture}\\[2pt]
{\scriptsize \textcolor{teal!70!black}{\rule[0.4ex]{1.2em}{1.2pt}}~Quad9\quad \textcolor{orange!80!red}{\rule[0.4ex]{1.2em}{1.2pt}}~Cloudflare 1.1.1.2\quad \textcolor{blue!50!black}{\rule[0.4ex]{1.2em}{1.2pt}}~Hagezi TIF\quad {\rule[0.4ex]{1.2em}{0.6pt}}~Steven Black (dashed)}
\caption{Share of live own-domain phishing blocked at each of the 13 checkpoints, by feed (Atlanta). Checkpoints are spaced evenly (categorical axis); the populations differ by checkpoint.}\label{fig:feeds}
\end{figure}

CERT Polska domains are 82\% of the primary population, so the pooled numbers mostly describe them. Splitting by feed (Table~\ref{tab:feeds}, Figure~\ref{fig:feeds}) shows two
different pictures. On CERT Polska domains every consumer converges to nearly 100\% but at a different time: Quad9 by 6 hours (99.8\%), Hagezi TIF by 12 hours (99.9\%), Cloudflare 1.1.1.2
by 24 to 168 hours (98.4\% at 24 hours), Steven Black only at 168 hours (99.2\%, against 2.3\% at 24 hours). That pattern, with Steven Black matching none of the OpenPhish own-domain phishing,
is what ingestion of the CERT Polska list at different cadences would produce. On CERT Polska domains the study measures how quickly each service imports a public warning list, not how well it detects phishing it has not been told about.

On OpenPhish own-domain phishing, which we treat as the independent sample (it may share intelligence with a service, as Section~\ref{sec:threats} notes), the picture is different.
Cloudflare 1.1.1.2 is ahead of Quad9 at all 13 checkpoints in Atlanta and at each tested checkpoint (1, 6, 24 and 168 hours) on every vantage (exact McNemar, uncorrected: $p<0.005$ at 24 hours, $p<10^{-4}$ at the others), with 70\% at one hour. Quad9 reaches 62\% at 24 hours and then lapses:
on the same 239 OpenPhish domains live at both 24 and 168 hours, Quad9 stops blocking 95 and starts blocking 4 (56\% to 18\%), while Cloudflare stops blocking 2 and starts blocking 1 (70\% and 70\%).
Hagezi TIF blocks 33\% at one hour, 59\% at 6 hours and 81\% at 24 hours, above both upstreams from 24 hours on. Combining a local TIF list with an upstream adds a lot: Cloudflare plus TIF blocks 78\%, 82\%, 89\% and 84\% at 1, 6, 24 and 168 hours,
Quad9 plus TIF 35\%, 67\%, 88\% and 78\% (Atlanta; $n=426$, 387, 345, 247).

\begin{table}[t]
\centering\small\setlength{\tabcolsep}{5pt}
\begin{tabular}{@{}llrrrr@{}}
\toprule
& & \multicolumn{4}{c}{Hours after first sighting} \\
\cmidrule(l){3-6}
Feed & Arm & 1 & 6 & 24 & 168 \\
\midrule
OpenPhish & Quad9              & 11.7 & 28.9 & 61.7 & 18.2 \\
(own-domain) & Cloudflare 1.1.1.2 & \textbf{70.4} & \textbf{71.6} & 72.2 & \textbf{69.2} \\
          & Hagezi TIF         & 32.6 & 58.7 & \textbf{81.4} & 76.9 \\
          & Hagezi PRO++       & 13.1 & 20.7 & 22.0 & 18.2 \\
          & Steven Black       & 0.0 & 0.0 & 0.0 & 0.0 \\
          & $n$                & 426 & 387 & 345 & 247 \\
\midrule
CERT Polska & Quad9              & 7.9 & \textbf{99.8} & \textbf{99.7} & \textbf{100} \\
(own-domain) & Cloudflare 1.1.1.2 & 2.0 & 8.0 & 98.4 & \textbf{100} \\
          & Hagezi TIF         & 5.5 & 66.1 & 95.5 & \textbf{100} \\
          & Hagezi PRO++       & 0.5 & 5.2 & 10.0 & 17.4 \\
          & Steven Black       & 0.0 & 0.0 & 2.3 & 99.2 \\
          & $n$                & 2007 & 1902 & 1550 & 1182 \\
\bottomrule
\end{tabular}
\caption{Own-domain live phishing blocked (\%) by feed, Atlanta. Frankfurt and Singapore differ from Atlanta by at most 5.3 points on OpenPhish for the two upstreams (Quad9 at 6 hours: 34.2 and 32.3).}\label{tab:feeds}
\end{table}

\subsection{Vantage effect}
Quad9's early speed depends on where it is queried, but only on CERT Polska domains. At one hour Quad9 blocks 7.9\% (Atlanta), 34.0\% (Frankfurt) and 26.1\% (Singapore) of live CERT Polska own-domain phishing;
on OpenPhish domains it is 11.7, 12.2 and 12.2\%. In the pooled sample the three vantages converge by three hours (87.3, 87.4 and 87.6\%), so the vantage effect is a lag of one to two hours in importing the CERT Polska list,
not a different end state. Cloudflare 1.1.1.2 returned identical verdicts on all three vantages. Each vantage reaches different Quad9 sites, as the hourly \texttt{id.server} records show.

\subsection{Shared hosting}
On live shared-hosting phishing (Atlanta, $n\approx 2{,}900$) Cloudflare blocks 88\% at one hour and 97\% at 24 hours and Quad9 4\% and 8\% (168 hours: 97.6\% and 6.9\%); Hagezi TIF blocks 0.1\% and 3.8\%, the Badware Hoster list 5 to 7\%.
The result is dominated by one platform: \texttt{pages.dev} is 2{,}251 of the 2{,}880 live shared-hosting domains at 24 hours, and Cloudflare blocks 2{,}211 of them against 42 for Quad9. Cloudflare also blocks most
\texttt{vercel.app} (141 of 144), \texttt{blogspot.com} (127 of 132) and \texttt{workers.dev} (99 of 129) domains; Quad9 blocks 65 of the \texttt{workers.dev} ones and few elsewhere. \texttt{pages.dev} is Cloudflare's own platform, so this
partly measures an operator acting on its own customers, and a household that uses these platforms legitimately would pay for platform-wide blocks. The false-positive sample cannot measure that cost.

\subsection{Local lists with wildcard matching}
Counting parent matches matters: for Hagezi TIF at 24 hours (Atlanta, own-domain, live) exact-only matching gives 80.4\% and parent matching 93.0\%; PRO++ gives 8.7\% and 12.2\%.
On the pilot's definition of live (any domain the control answers) TIF reaches 95.0\% at 168 hours against 81.2\% exact-only, so exact-only matching understates it by about 14 points.
TIF is the strongest single list: 10.3\% at one hour, 23\% at two, 65\% at six and 96\% at 12 hours; PRO++ stays under 23\% at any checkpoint. The hypothesis that the best single Hagezi list blocks under 10\% at one hour (H6, part one) fails by a hair (10.3 to 10.5\%), and
the union of the Hagezi lists reaches the better upstream's 168-hour share (94.7\%) at 12 hours, not after 24 hours (H6, part two), so H6 is not supported. The Hagezi secondary lists (Badware Hoster, Dynamic DNS) add under 3\% on own-domain phishing. Steven Black lists almost nothing before 48 hours.

\subsection{False positives}
Of 2{,}558 popular domains the control resolved (Atlanta; Frankfurt and Singapore are identical), over 16 daily queries: Quad9 listed 6 (0.2\%), Cloudflare 1.1.1.2 11 (0.4\%), Hagezi TIF 16 (0.6\%), Steven Black 22 (0.9\%) and Hagezi PRO++ 118 (4.6\%).
These are listed popular domains, not automatically errors. Names were released with the data for review.
\paragraph{Review of the listed popular domains.} The registration called for hand review of every Quad9, Cloudflare and TIF hit. An AI assistant (Claude) classified the 19 distinct domains from their names and blocking pattern without visiting the sites, so several remain unclear. Of the six Quad9 domains, three are abused or malicious (a gambling look-alike, casino spam and \texttt{ct.ws}, a free-hosting apex widely abused), one is legitimate (\texttt{google.co.ma}, blocked on 4 of 16 days only), and two are unclear. Of the 11 Cloudflare domains, six are abused or malicious, one is an abused free-hosting domain, one is ad-related, and three are unclear; none is clearly legitimate. Of the 16 TIF domains, one is legitimate (\texttt{staticfile.org}, a public CDN), two are ad or tracker, and most of the rest abused or unclear. So the 0.2 to 0.6\% rates overstate clear errors: we find two clearly legitimate domains across the three arms, and the classifications are a first pass that a human reviewer should confirm. The classified sheet is \texttt{false\_positive\_domains.csv}.

\subsection{Sensitivity}
Counting a block only when the Extended DNS Error confirms it, using Google instead of 1.1.1.1 as the control, and counting redirected pages as live each move the headline shares by at most 3.4 points; the largest change is counting redirected pages as live (Quad9 at one hour from Frankfurt 33.6\% against 30.2\%). Warned pages, 28\% of all sampled domains, are almost always already blocked (99\% of own-domain ones by both services at 24 hours), so counting them as live matters for the denominators; they are reported as their own class.

%--------------------------------------------------------------------
\section{Threats to Validity}\label{sec:threats}
\textbf{Feed circularity.} The CERT Polska list appears to be ingested by Quad9, Cloudflare, Hagezi TIF and (weekly) Steven Black, so on that feed the study measures ingestion lag. OpenPhish is not shown to be independent either: Quad9's temporary blocks of OpenPhish domains
(Section~\ref{sec:feeds}) and Cloudflare's steady 70\% could reflect their own use of that feed or one derived from it. We did not draw a feed-independent sample, such as newly issued certificates labelled by our own crawler.
\textbf{Small independent sample.} The OpenPhish own-domain population is 714 domains, 247 to 431 per checkpoint.
\textbf{Survivorship.} Denominators shrink over time because only live pages count, so a curve mixes blocking with who stays live; paired same-domain comparisons (Section~\ref{sec:feeds}) avoid this.
\textbf{Few vantages.} Three machines of one provider, not residential lines.
\textbf{Labeller.} Rule-based heuristics with the gaps found in the validation above; validation was by an AI assistant from stored evidence.
\textbf{Phishing only.} The services also block malware and botnet domains, which we did not sample; the ranking could differ there. \textbf{Resolution only.} We measure DNS blocking, not harm. \textbf{One week.} Blocks that arrive or lapse after 168 hours are not seen.
\textbf{Scheduling.} A Singapore DNS outage produced a few failed list or feed polls; no query was late and the sample sets are identical except 18 domains.

%--------------------------------------------------------------------
\section{Discussion and Recommendation}
Applying the registered decision rules (Section 7 of the registration) to the pooled tests lands in two rows: the order flips between early and late (Quad9 at 6 hours, Cloudflare at 168 hours), and the order at one hour differs by vantage.
The stratification adds what the pooled numbers hide.

\textbf{Which upstream.} For phishing the services have not already been told about, Cloudflare 1.1.1.2 is the better single upstream: it blocks about 70\% of OpenPhish own-domain phishing from first sighting to 168 hours, and its coverage does not depend on the vantage.
Quad9's blocks of the same domains are late (12\% at one hour) and temporary (62\% at 24 hours, 18\% at 168 hours). Where a warning list such as CERT Polska's is the source, Quad9 imports it within hours and Cloudflare within a day.
A household that wants protection in the first hours after a domain reaches a public warning list is better served by Quad9; one that wants steady coverage across days and platform-hosted phishing is better served by Cloudflare.

\textbf{Local lists.} Hagezi TIF is worth running next to either upstream: alone it beats both upstreams on OpenPhish phishing from 24 hours, and with Cloudflare 1.1.1.2 it reaches 84 to 89\% from 24 to 168 hours. Hagezi PRO++ adds ad and tracker blocking, not phishing coverage, and
costs 4.6\% of popular domains. Steven Black's list is not a phishing list at these timescales.

\textbf{Where the resolver is.} Quad9's early performance depends on location and mainly on importing the CERT Polska list; Cloudflare's does not.
These recommendations are about fresh phishing only; malware and botnet coverage, which these filters also provide, was not measured and could change the choice. They rest on a smaller independent sample than the pooled tests and one three-vantage week; they do not rank the services in general.
Before adopting either, test the path from your own line: a service that fails often from your ISP protects less than a weaker one that is always reachable \cite{pilot}.

\section{Deviations from the Registration}\label{sec:dev}
(1) Singapore sampled 18 fewer CERT Polska domains at the cutoff; analyses use the common set. (2) The per-feed stratification is post hoc. (3) The labeller validation was done by an AI assistant from stored titles and features, not by the author on page views, and it found three rule gaps; the registered labels stay primary and a re-scored sensitivity analysis is reported. (4) The false-positive review was done by the same assistant from names and blocking patterns only, without visiting the sites. (5) The author did not label or review anything by hand; the registration's wording (``the author hand-labels'') was not followed.

%--------------------------------------------------------------------
\section{Data and Code Availability}
Code (MIT) and data (CC BY 4.0) are archived on Zenodo \cite{dataset2}: aggregate counts behind every table cell, labeller class counts, false-positive counts and domains,
list-version manifests, and per-domain outcomes for CERT Polska domains keyed by a salted hash from which the domains cannot be recovered. The CERT Polska list may be used for any purpose \cite{certpl}.
OpenPhish's community-feed terms forbid making feed information available to third parties without written permission \cite{openphishterms}, so OpenPhish results are aggregate counts only.
The registration is \url{https://doi.org/10.5281/zenodo.24602796}; this paper is archived at \url{https://doi.org/10.5281/zenodo.24098122} (the DOI that always resolves to the latest version).

\section*{Ethics and Disclosure}
The study sends ordinary DNS queries for publicly listed phishing domains. The labeller validation and the false-positive review were done by an AI assistant (Claude) under the author's direction; the author is responsible for the paper. The labeller makes one GET of the home page of each domain from an isolated machine, reads at most 64 KB, executes no scripts, submits no forms and stores no bodies.
The author has no commercial relationship with Quad9, Cloudflare, Vultr or any list maintainer. Self-funded.

%--------------------------------------------------------------------

\end{document}